\documentclass[lettersize,journal]{IEEEtran}
\IEEEoverridecommandlockouts
\usepackage{cite}
\usepackage{amsmath,amssymb,amsfonts}
\usepackage{algorithmic}
\usepackage{graphicx}
\usepackage{textcomp}
\usepackage{xcolor}
\usepackage{diagbox}
\usepackage{ragged2e}
\usepackage{bm}
\usepackage{url}
\usepackage{array,multirow}

\begin{document}
\bstctlcite{BSTcontrol}

\title{\vspace{-10pt} Measurement-Driven Configurable Load Power Profiles for AI Data Centers\vspace{-8pt}}
 \author{
    \vskip 1em
	
 	Rui Kong, \emph{Member,~IEEE}
     and Subham Sahoo, \emph{Senior Member,~IEEE}
     \vspace{-18pt}
     }
\maketitle

\begin{abstract}
Dynamic response studies of AI data centers require practical workload power profiles that generally exhibit large periodic fluctuations. Using a predefined periodic power signal is too ideal to reflect realistic fluctuating load behavior, while raw power measurements prevent flexible demand adjustment for characterizing different load conditions. This paper develops a measurement-driven method to generate configurable GPU workload power profiles, providing a practical load excitation framework for evaluating the dynamic responses of data center power supply systems. First, measured power cycles are divided into multiple states, including low- and high-power plateaus with falling and rising transitions. Normalized waveform templates are then extracted for each state. Thus, new power profiles can be flexibly generated by rescaling the templates with specified plateau levels and state durations, which also retain the representative power waveform shapes. Multiple sources of variability are also involved, where three separate gains scale within-state power fluctuations, cycle-to-cycle variations in power levels, state durations, and offsets in these parameters between runs. Moreover, the generated GPU power profiles can be further scaled, time-shifted, and aggregated across rack groups for mapping them to facility-level demand, also including fixed non-GPU loads and conversion losses. In the application cases, the generated power profiles are used as the power demand input to the electrical model of the grid-interfaced uninterruptible power supply (UPS) system, demonstrating the effectiveness and flexibility of the proposed method for dynamic response testing of data center power supply systems.

\end{abstract}



\definecolor{limegreen}{rgb}{0.2, 0.8, 0.2}
\definecolor{forestgreen}{rgb}{0.13, 0.55, 0.13}
\definecolor{greenhtml}{rgb}{0.0, 0.5, 0.0}

\vspace{-5pt}
\section{Introduction}
\IEEEPARstart{A}{I} data centers pose challenges to the power supplies due to their rapidly growing and highly concentrated electricity demand~\cite{IEA2025EnergyAI}. Periodic GPU power excursions during AI training and fine-tuning serve as load excitations for data center power supply systems, which varies considerably depending on the data scale, model size, operating conditions, and hardware configuration~\cite{Gregersen2024InputPower}. Differences in the power level and timing of load changes can affect system response and operational stability margins~\cite{Review_fctg}, which requires reconfigurable modeling and representations of both the power supply stage as well as the AI workload demand.

Traditional electrical load power demand is typically characterized by the ZIP model (i.e., constant impedance, current, power model)~\cite{Leinakse2021Conversion}. The power electronic reconnecting and ceasing (PERC1) model further provides an aggregate positive-sequence representation, accounting for voltage-dependent power demand, current limits, and protection logic of load disconnection and reconnection~\cite{PowerWorldPERC1}. Moreover, detailed electromagnetic transient (EMT) models of data centers~\cite{Sun2022Dynamic}, positive-sequence models of the UPS-to-server power delivery chain~\cite{Zhao2026PowerDelivery}, and switching models of centralized UPS~\cite{VasquezPlaza2026UPS} have been developed to support different forms of stability assessment or response analysis after grid disturbances. However, these models do not sufficiently cover all time-varying load conditions from AI workloads. Thus, the power profile of AI workload during training, inference or fine-tuning tasks is necessary to specify the load level, timing, and rate of change, which directly affects the system response performance and operating limits~\cite{Li2025Dynamics}.

One straightforward approach is to use measured workload power traces as the load excitations, which preserves the original waveform shapes and temporal variations~\cite{Choukse2025Power, Vercellino2026Profiles}. However, this approach is entirely fixated on the recorded power profile and does not provide full coverage of different workload conditions. In practice, changes in batch size or model size can alter the power drawn by a GPU cluster, while changes in training settings, such as sequence length can alter computation time~\cite{Elsayed2026HighResolution}. Moreover, concentrated activation or deactivation of GPU activity can produce more abrupt power transitions, leading to different power variation rates. Thus, explicit settings of these power characteristics can provide corresponding test excitations for assessing system responses and control behavior of data center supplies under different workload conditions. 

\begin{table*}[t]
\caption{Comparison of Representative Power-Profile Constructions}
\label{tab:profile_comparison}
\centering
\begingroup
\color{black}
\fontsize{8.5}{9}\selectfont
\setlength{\tabcolsep}{3pt}
\renewcommand{\arraystretch}{1.0}
\begin{tabular*}{\textwidth}{
@{\extracolsep{\fill}}
>{\centering\arraybackslash}m{0.105\textwidth}|
>{\centering\arraybackslash}m{0.235\textwidth}|
*{3}{>{\centering\arraybackslash}m{0.105\textwidth}}
>{\centering\arraybackslash}m{0.115\textwidth}
>{\centering\arraybackslash}m{0.145\textwidth}
@{}}
\hline
\multicolumn{2}{c|}{Category of power profiles}
& \shortstack{Power level\\settings}
& \shortstack{Timing\\settings}
& \shortstack{Transition\\settings}
& \shortstack{Variability\\settings}
& \shortstack{Inherent \\waveform shape} \\
\hline
\multicolumn{2}{c|}{
Replay of raw measurements~\cite{Choukse2025Power,Vercellino2026Profiles}}
& $\times$ & $\times$ & $\times$ & $\times$ & $\checkmark$ \\
\hline
\multirow{5}{*}{\shortstack{Prescribed\\Periodic\\Signals}}
& Fixed-value power~\cite{Hossain2025Impact}
& $\checkmark$ & $\times$ & $\times$ & $\times$ & $\times$ \\
& Square waveform~\cite{Valverde2025Forced}
& $\checkmark$ & $\checkmark$ & $\times$ & $\times$ & $\times$ \\
& Sinusoidal waveform~\cite{Zhao2026PowerDelivery}
& $\checkmark$ & $\checkmark$ & $\triangle$ & $\times$ & $\times$ \\
& Trapezoidal waveform~\cite{Ko2026GridAware}
& $\checkmark$ & $\checkmark$ & $\checkmark$ & $\triangle$ & $\times$ \\
& Stochastic profiling~\cite{Ko2026WideArea}
& $\checkmark$ & $\checkmark$ & $\times$ & $\checkmark$ & $\times$ \\
\hline
\multicolumn{2}{c|}{Proposed method}
& $\checkmark$ & $\checkmark$ & $\checkmark$ & $\checkmark$ & $\checkmark$ \\
\hline
\end{tabular*}\par
\vspace{2pt}
\noindent\begin{minipage}{\textwidth}
\fontsize{7.5}{8.5}\selectfont
$\checkmark$: Available;
$\times$: Not available;
$\triangle$: Limited.
\end{minipage}
\endgroup
\vspace{-20pt}
\end{table*}

\begin{figure}[t]
\centering
\includegraphics[width=1 \columnwidth]{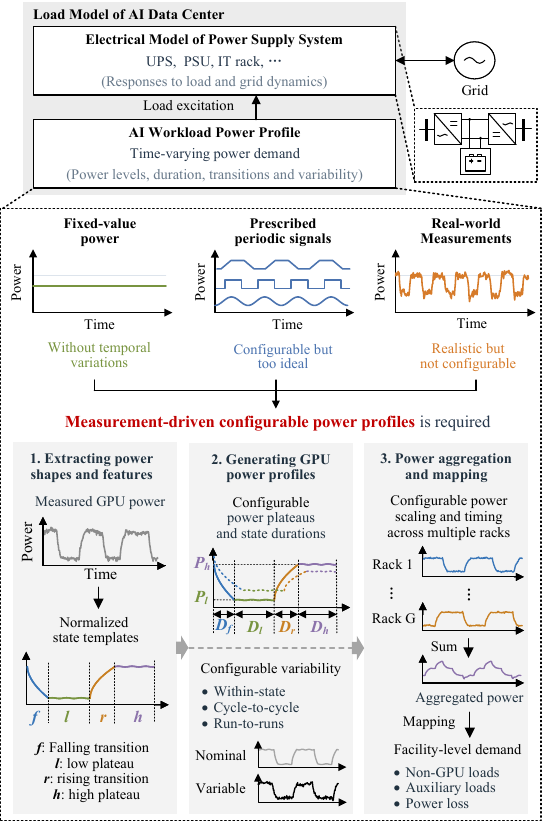}
\vspace{-15pt}
\caption{ AI data-center load characterization consisting of an electrical model and a workload power profile, motivating the proposed configurable power profile generation model.}
\label{Power_profile_compare}
\vspace{-10pt}
\end{figure}

Several excitation approaches allow selected power characteristics to be configured, as summarized in Table~\ref{tab:profile_comparison}. Fixed-value power profiles specify operating levels~\cite{Hossain2025Impact}, but the temporal variation behavior is omitted. Prescribed periodic power profiles, such as the square-wave~\cite{Valverde2025Forced} and sine-wave loads~\cite{Zhao2026PowerDelivery}, allow power fluctuation amplitude and frequency to be flexibly varied, while trapezoidal power inputs additionally represent finite rising and falling transitions with adjustable changing rates~\cite{Ko2026GridAware}. However, measured GPU power can fluctuate within plateaus and change nonlinearly during transitions, so approximating these waveforms with flat plateaus and linear transitions may affect the accurate assessment of dynamic responses and stability margins. This motivates the power profile construction approach to retain measurement-driven waveform shape, while allowing power feature parameters to be configured. On the other hand, raw power measurements also contain local fluctuations and differences between successive power cycles and repeated executions~\cite{Vercellino2026Profiles}. Such variability is relevant to test near operating limits, where occasional power excursions or timing changes may produce unexpected responses absent under ideal nominal conditions. An extended approach in~\cite{Ko2026WideArea} introduced stochastic intra-phase variations using Gaussian processes, but parameter ranges are empirically informed. All sources of variability need a measurement-driven reference, allowing their magnitude to be properly configured and adjusted for different test conditions.

Moreover, AI workload power measurements are usually available at the GPU level and may need to be aggregated to the load interface retained in the electrical model of the power supply system~\cite{Patel2024LLMPower, Gyang2026GridIntegrated}. Specifically, when downstream distribution and conversion stages of the power supply system are modeled explicitly, GPU power profiles can be directly applied at their corresponding load interfaces~\cite{Zhao2026PowerDelivery}. However, for UPS-level studies, the GPU profiles are aggregated across the IT racks and mapped to an equivalent load at its inverter output~\cite{Wang2026PSCAD}. In addition to non-GPU load, auxiliary loads, and the associated conversion losses, power aggregation mechanisms should also account for the relative timing of each rack's workload. Racks participating in the same synchronous training task can experience coincident power changes, whereas separately scheduled tasks may start at different times~\cite{Choukse2025Power}. The resulting overlap of power excursions affects aggregate power peaks and temporal variations~\cite{Wang2013ACE}, motivating tests with different degrees of workload synchronization. 

\begin{figure*}[t]
\centering
\includegraphics[width=2\columnwidth]{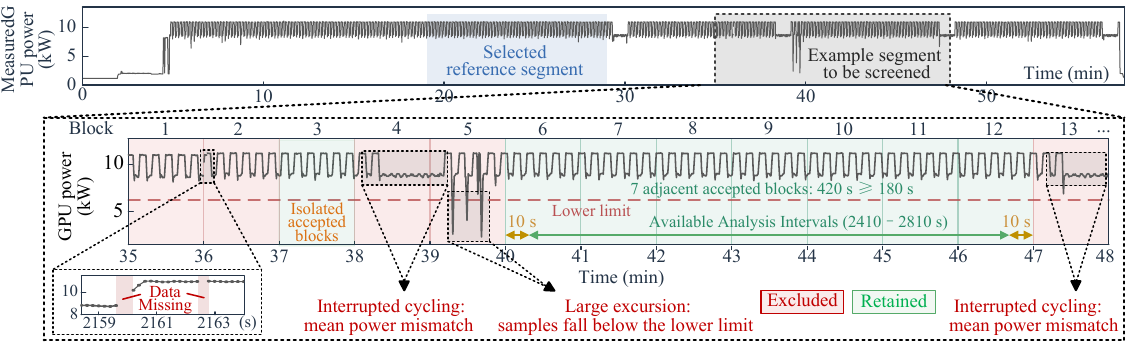}
\vspace{-5pt}
\caption{Effective data block screening and analysis interval merging — Power data blocks with missing data, interrupted cycling, and large excursions are eliminated, while adjacent accepted blocks are merged into available analysis intervals.}
\label{Interval_selection}
\vspace{-10pt}
\end{figure*}

Therefore, this paper develops a measurement-driven framework to generate AI workload power profiles with configurable power magnitudes, transition timing, random variability, and aggregation settings for electrical testing of data centers, as shown in Fig.~\ref{Power_profile_compare}. The main contributions are as follows:
\begin{enumerate}
    \item A measurement-driven method is developed to generate configurable GPU power profiles, which allows load power levels and state durations to be flexibly adjusted, while preserving the waveform shapes extracted from measured power data.

    \item Multiple sources of power variability are considered in power profiles, including within-state fluctuations, cycle-to-cycle variations, and run-to-run offsets. Their baseline magnitudes are estimated from measurements, and separate gains allow each variability to be independently adjusted for different test conditions.

    \item A configurable aggregation procedure extends GPU power profiles to an equivalent facility-level demand, accounting for group scaling, relative timing, non-GPU loads, and conversion losses. EMT case studies demonstrate the application of the generated power profiles in assessing control performance, transient responses, and stability under different load conditions.
   
\end{enumerate}

The rest of this paper is organized as follows. Section \uppercase\expandafter{\romannumeral2} presents the proposed measurement-driven framework for GPU power profile generation and facility-level aggregation. Section \uppercase\expandafter{\romannumeral3} demonstrates the configuration of power cycle features, variability, and rack synchronization. Section \uppercase\expandafter{\romannumeral4} applies the generated profiles to an EMT model of a UPS-based data center system to assess electrical responses under different load conditions. Section \uppercase\expandafter{\romannumeral5} concludes this paper.

\section{measurement-driven Modeling of Configurable AI Load Power Profile}

\subsection{Data Preprocessing and Analysis Interval Selection}

The publicly available dataset of generative AI workload power profiles released by the National Laboratory of the Rockies (NLR) \cite{Vercellino2026Profiles} is used to construct the model prototype. The selected measurements correspond to five repeated Llama-2 70B fine-tuning runs using Low-Rank Adaptation (LoRA), where each run uses four compute nodes, each equipped with four NVIDIA H100 GPUs, giving 16 GPUs in total. Only GPU telemetry power is used for subsequent modeling. CPU and other non-GPU consumption are not included. Their contribution is introduced later when scaling the generated GPU power profile to the facility level. It is worth mentioning that users can replace the dataset to adapt to other GPU configurations and operating scenarios.

To ensure the generated power profile can characterize representative periodic power waveforms during normal AI computation, appropriate analysis intervals need to be identified from raw measurements. As shown in Fig. \ref{Interval_selection}, all power traces are divided into multiple 60-s blocks, and a reference segment from the first measured run provides typical lower and upper power levels, mean power, and fluctuation range, which are used as evaluation criteria to screen the effective blocks. This screening process eliminated irregular start-up/shutdown behaviors, abnormal sampling with missing data, non-typical conditions with interrupted power cycling, and large power excursions. Then, adjacent accepted blocks are merged into continuous analysis intervals of at least 180 seconds (removing a 10-s margin from each end to reduce boundary effects), clarifying the representative operating conditions to which the fitted model applies.

\subsection{Configurable GPU Power Profile Generation}\label{CPPG}

\subsubsection {Cycle Segmentation and Feature Extraction}
\begin{figure}[t]
\centering
\includegraphics[width=1\columnwidth]{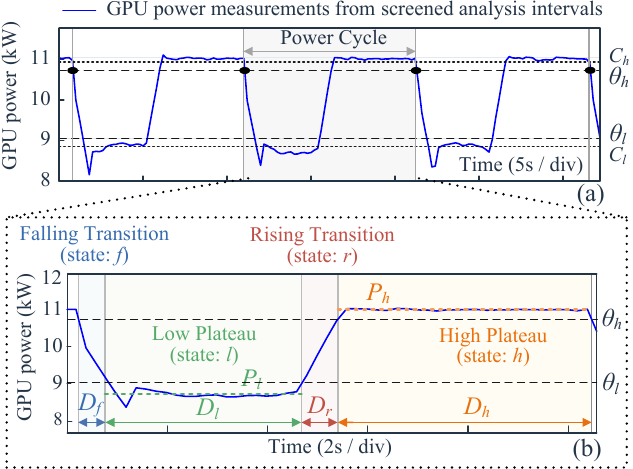}
\vspace{-15pt}
\caption{ Measured power cycle with four states and six features — (a) Threshold-based cycle boundary identification, (b) State segmentation and feature extraction in each valid power cycle.}
\label{Cycle_segmentation}
\vspace{-10pt}
\end{figure}

The screened analysis intervals exhibit periodic high- and low-power patterns, as shown in Fig. \ref{Cycle_segmentation}(a), but local fluctuations can obscure transition boundaries. Therefore, a consistent segmentation procedure is needed to identify the main power cycle structure and extract comparable features across cycles. For this purpose, two-cluster grouping is applied to extract a lower power center $C_l$ and an upper power center $C_h$, which are further used to define two thresholds:
\begin{equation}
\begin{cases}
\theta_l = C_l + 0.1(C_h-C_l)\\
\theta_h = C_h - 0.1(C_h-C_l)
\end{cases}
\label{eq:measurement_transition_thresholds}
\end{equation}
where, $\theta_l$ and $\theta_h$ are the lower and upper transition thresholds, which are obtained by slightly narrowing the two centers, as shown in Fig. \ref{Cycle_segmentation}(a). Thus, the boundary can be focused on the main rising and falling phases, avoiding interference caused by fluctuations near the plateau.

A complete cycle extends from one downward crossing of the upper threshold to the next. As shown in Fig. \ref{Cycle_segmentation}(b), the threshold crossing points within an interval define four successive states, i.e., falling transition, low plateau, rising transition, and high plateau, denoted as $s\in\{f,l,r,h\}$. 

Furthermore, for each measured cycle, six principal features can be extracted as:
\begin{equation}
\mathbf{x} = \left(
D_{f},D_{l},D_{r},D_{h},P_{l},P_{h}
\right)^\top
\label{eq:measurement_cycle_features}
\end{equation}
where, $\mathbf{x}$ is defined as the feature vector, $D_{f}$, $D_{l}$, $D_{r}$, and $D_{h}$ are the durations of corresponding states, respectively. $P_{l}$ and $P_{h}$ denote the mean power of the original samples assigned to the low and high plateaus. These features of each cycle are retained alongside the original power waveforms for subsequent template construction.

Each cycle's features may vary, but a baseline feature vector $\mathbf{x}_{b}=\left(
D_{f, b}, D_{l, b}, D_{r, b}, D_{h, b},  P_{l, b}, P_{h, b}
\right)^\top$ can be extracted to represent their typical values. By first averaging the feature vectors of the valid
cycles within each measured run and then averaging these run means
with equal weights, we obtain:
\begin{equation}
\mathbf x_{\mathrm{b}}
=\frac{1}{J}
\sum_{j=1}^{J}\overline{\mathbf x}_j=
\frac{1}{J}
\sum_{j=1}^{J}
\left(
\frac{1}{N_j}
\sum_{n=1}^{N_j}\mathbf x_{j,n}
\right)
\label{eq:baseline_feature_estimation}
\end{equation}
where, $J$ is the number of measured runs, $\overline{\mathbf x}_j$ is the mean feature vector in run $j$, $N_j$ is the number of available measured cycles in run $j$, and $\mathbf x_{j,n}$ is the feature vector of measured cycle $n$ in run $j$. In the subsequent workflow, although cycle features used for power profile generation can be flexibly configured, their values should refer to this set of baseline values to assess their deviation from the actual measurements.

Note that the identified four power states just describe power waveform geometry observed in the selected dataset, and their correspondence to computation tasks cannot be verified without synchronized event logs. Other datasets may exhibit a different number or sequence of power states and require corresponding adjustments to the segmentation procedure.

\subsubsection{Normalized State Template}
The extracted baseline features can describe the typical cycle duration and power levels of periodic AI workload, but they cannot uniquely determine the waveform shape. For example, a rising transition that lasts 1 second could be a linear rise, or it could start fast and then slow down. Therefore, for practical power profile generation, state templates are needed to characterize the inherent shape of measured power. For state $s$ in measured cycle $n$, its time and power are normalized as:
\begin{equation}
 \xi=\frac{t-t_{s,n}}{D_{s,n}},\qquad
 y_{s,n}(t)=\frac{P_n(t)-P_{l,n}}{P_{h,n}-P_{l,n}}
 \label{eq:normalization}
\end{equation}
where, $t$ denotes a sample instant, $t_{s,n}$ represents the state's onset, and $P_n(t)$ is the measured GPU power. $P_{l,n}$, $P_{h,n}$ and $D_{s,n}, \: s\in\{f,l,r,h\}$ are the corresponding features of the measured cycle $n$.

\begin{figure}[t]
\centering
\includegraphics[width=1\columnwidth]{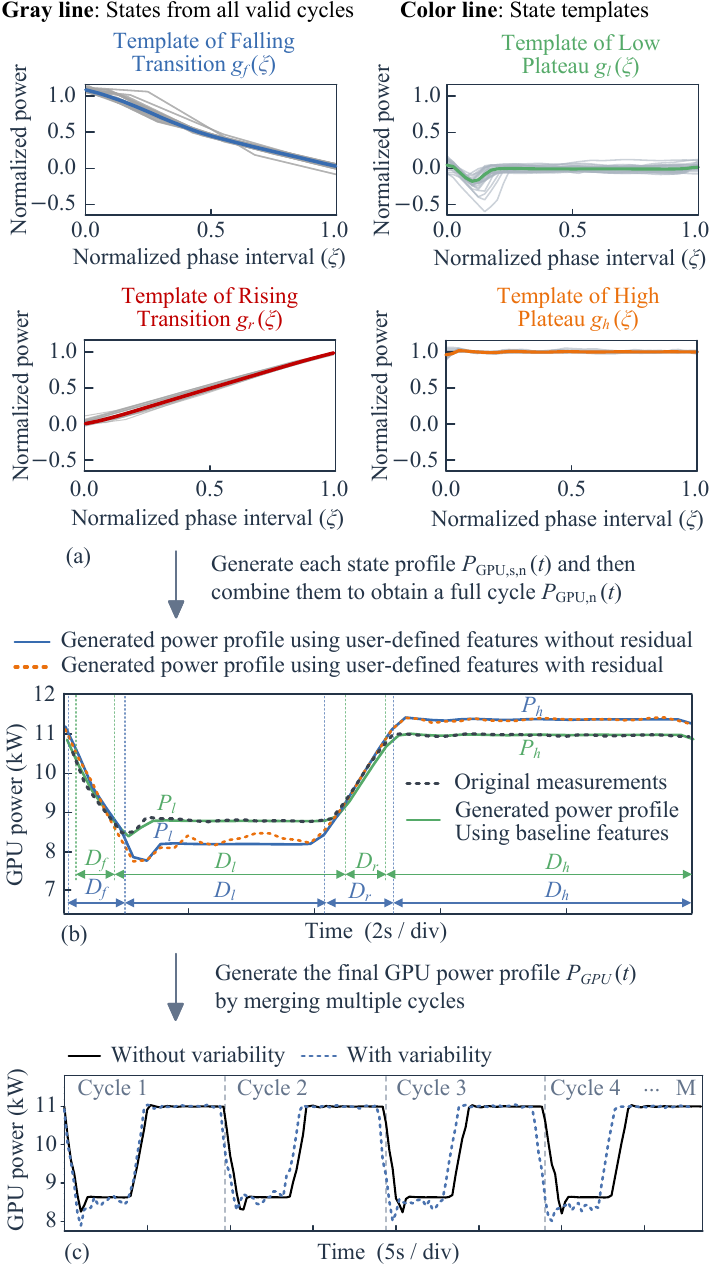}
\vspace{-15pt}
\caption{State-template-based configurable power profile generation — (a) Construction of normalized state templates from measurements; (b) Single-cycle power profile generation with adjustable features; (c) Multi-cycle synthesis with and without variability.}
\label{Templates}
\vspace{-15pt}
\end{figure}

Power normalization expresses the waveform relative to its low and high plateau levels, separating its shape from its absolute magnitude. Time normalization maps each state to the phase interval $0\leq \xi\leq1$. To enable pointwise comparison across state segments with different durations, each normalized state segment is linearly interpolated onto equally spaced phase points of the phase interval, and then a representative template is obtained from the point-wise median using:
\begin{equation}
g_s(\xi)=
\operatorname{median}_{n\in\mathcal F}
y_{s,n}(\xi)
 \label{eq:Median template}
\end{equation}
where, $g_s(\xi)$ is the fitted template for state $s$, and $\mathcal F$ is the set of all valid measured cycles. \eqref{eq:Median template} can be interpreted such that, given a state $s$ and phase point $\xi$, the median of the normalized power for all valid measured cycles is calculated as the template value at that point. It ends up with four state templates $g_f(\xi)$, $g_l(\xi)$, $g_r(\xi)$, and $g_h(\xi)$, corresponding to falling transition, low plateau, rising transition, and high plateau states, as shown in Fig. \ref{Templates}(a). These templates represent the shapes of each state, thereby providing consistent scaling references for subsequent power profile generation.

\subsubsection{Power Profile Generation}
Based on the normalized templates $g_s(\xi)$ that describe the original power waveform shape, the corresponding GPU power profile for state $s$ in generated cycle $m$ can be reconstructed as:
\begin{equation}
\begin{aligned}
 P_{\mathrm{GPU, s, m}}(t)=P_{l,d}+({P_{h,d}-P_{l,d}})[g_s(\xi)]
 \\
 =P_{l,d}+({P_{h,d}-P_{l,d}})[g_s(\frac{t-t_{s,m}}{D_{s,d}})]
 \end{aligned}
 \label{eq:waveform}
\end{equation}
where, $t_{s,m}$ is the onset of generated states, and $\mathbf{x}_{d}=\left(
D_{f, d}, D_{l, d}, D_{r, d}, D_{h, d},  P_{l, d}, P_{h, d}
\right)^\top$ denote desired cycle features for power profile generation. 

Specifically, the power profiles are generated through expanding durations of state templates by $D_{s, d}$, $\: s\in\{f,l,r,h\}$, and scaling power plateaus of state templates by $P_{l, d}$ and $P_{h, d}$. The desired cycle features $\mathbf{x}_{d}$ can use the fitted baseline in \eqref{eq:baseline_feature_estimation} or user-defined values. If $\mathbf{x}_{d}$ adopts the baseline values, i.e., $\mathbf{x}_{d}$ = $\mathbf{x}_{b}$, the generated power profile will be approximately equivalent to the reconstructed signal of the original measurements, as shown in Fig. \ref{Templates}(b). However, these desired cycle features can also be specified by users within a reasonable range, allowing for flexible configuration of the generated power profile to test different potential operating conditions, which is one of the main advantages of the proposed method.

It is worth mentioning that in \eqref{eq:waveform}, index $m = 1, 2,\ldots, M$, where $M$ denotes the user-defined number of cycles contained in the generated power profile. In other words, the number of generated cycles should be distinguished from the number of measured cycles, indexed by $m$ and $n$, respectively.

Furthermore, as shown in Fig. \ref{Templates}(b), a complete power cycle generation is formed by concatenating the four state profiles in the order of falling transition, low plateau, rising transition, and high plateau, and can be expressed as:
\begin{equation}
P_{\mathrm{GPU},m}(t)=
\begin{cases}
P_{\mathrm{GPU},f,m}(t),
& t_{f,m}\le t<t_{l,m},\\
P_{\mathrm{GPU},l,m}(t),
& t_{l,m}\le t<t_{r,m},\\
P_{\mathrm{GPU},r,m}(t),
& t_{r,m}\le t<t_{h,m},\\
P_{\mathrm{GPU},h,m}(t),
& t_{h,m}\le t<t_{f,m}+T_m.
\end{cases}
\label{eq:complete_cycle_profile}
\end{equation}
where, $t_{s,n}, \: s\in\{f,l,r,h\}$ is the onset of corresponding states, and $T_{\mathrm{m}}$ is the duration of generated cycle $m$. Since the same features $\mathbf{x}_{d}$ are used to generate power cycles, $T_{\mathrm{m}}$ always equals to the desired cycle duration $T_{\mathrm{d}}$, calculated as $T_{\mathrm{m}} = T_{\mathrm{d}} = D_{f,d} + D_{l,d} + D_{r,d} + D_{h,d}$, and there are $D_{f, d} = t_{l,m} - t_{f,m}$, $D_{l,d} = t_{r,m} - t_{l,m}$, $D_{r,d} = t_{h,m} - t_{r,m}$, $D_{h,d} = t_{f,m} + T_m - t_{h,m}$.

Then, by concatenating all generated cycles $P_{\mathrm{GPU},m}(t)$, $m = 1,2,\dots, M$, a multi-cycle GPU power profile $P_{\mathrm{GPU}}(t)$ can be produced, as shown in Fig. \ref{Templates}(c). If no variability is considered, all the generated cycles have the same shape. Moreover, multiple runs of this power profile generation model will yield the same results.

\subsubsection{Variability of Generated Power Profiles}
Even with an unchanged nominal training configuration, repeated runs may experience different background resource conditions, and successive iterations may involve batches with different processing demands ~\cite{Gregersen2024InputPower}. Therefore, it is necessary to consider variability for power profile generation in practice, where several sources of variability could be involved. 

First, within-state fluctuations are represented by a state-dependent Gaussian residual. After power measurement normalization in \eqref{eq:normalization} and template construction in \eqref{eq:Median template}, the measured normalized residual for each state can be calculated as:
\begin{equation}
\widehat r_{s,n}(t)
=
y_{s,n}(t)-g_s(\xi)
\label{eq:measured_state_residual}
\end{equation}

Then, by calculating the standard deviation of all residual samples belonging to state $s$ across all valid measured cycles, the dimensionless residual amplitude parameter $\sigma_s$ of state $s$ can be obtained as $\sigma_s=\operatorname{Std}_{n\in\mathcal F, \: t\in D_{s, n}}\left\{\widehat r_{s,n}(t)\right\}$. 

Based on the fitted residual amplitude $\sigma_s$ from raw measurements, the random within-state residual $r_{s,m}(t)$ for state $s$ in generated cycle $m$ can be introduced in \eqref{eq:waveform} during power profile generation, given by:
\begin{equation}
 r_{s,m}(t)=\sigma_s\varepsilon_{s,m,t},\quad \varepsilon_{s,m,t}\sim\mathcal N(0,1)
 \label{eq:waveform_residual}
\end{equation}
\begin{equation}
  P_{\mathrm{GPU, s, m}}(t) =P_{l,d}+({P_{h,d}-P_{l,d}})[g_s(\xi)+\lambda_R r_{s,m}(t)]
 \label{eq:waveform_residual_intro}
\end{equation}
where, $\varepsilon_{s,m,t}$ is the independent standard
normal random variable, which is drawn once per generated sample of state $s$ in cycle $m$. The gain $\lambda_R$ controls the residual contribution in the power profile generation. Setting $\lambda_R=0$ will remove the impact of the within-state residual, whereas $\lambda_R=1$ uses the measured residual standard deviation as the amplitude reference of the generated residual. It should be noted that a larger $\lambda_R$ provides amplified sensitivity scenarios.

On the other hand, the desired cycle feature vector $\mathbf{x}_{d}$ defined in \eqref{eq:waveform} is identical for each generated cycle, but in practice, neighboring cycles can vary within a run, while repeated runs can also differ in the same operating condition. Thus, these two sources of variability are introduced to the originally unchanged cycle features $\mathbf{x}_{d}$ for power profile generation, and the updated variability-containing feature vector for generated cycle $m$ can be given as:
\begin{equation}
\mathbf x_{d, m}
=
\mathbf x_d
+
{\lambda_B\mathbf b}
+
{\lambda_V\mathbf v_m}
 \label{eq:feature vector}
\end{equation}

The vector $\mathbf b=(b_1,b_2,b_3,b_4,b_5,b_6)^\top$ in \eqref{eq:feature vector} represents a persistent random deviation from the six desired features $\mathbf{x}_{d}$, where indices $k$ ranging from 1 to 6 correspond to six features $D_{f}$, $D_{l}$, $D_{r}$, $D_{h}$, $P_{l}$, and $P_{h}$, respectively. Each component of $\mathbf b$ is generated as:
\begin{equation}
b_k=\sigma_{B,k}\epsilon_{B,k},
\quad
\epsilon_{B,k}{\sim}\mathcal N(0,1),
\quad k=1,\ldots,6
\label{eq:run_offset_components}
\end{equation}
where, $\epsilon_{B,k}$ is the independent standard normal
random variable, which is drawn once for each feature per generated run and remains fixed across all cycles within that run. $\sigma_{B,k}$ is the standard deviation of the $k$th feature means across the measured
runs, calculated as:
\begin{equation}
\sigma_{B,k}
=
\sqrt{\frac{1}{J-1}
\sum_{j=1}^{J}
\left(
\overline x_{j,k}-x_{\mathrm b,k}
\right)^2}
\label{eq:between_run_feature_variance}
\end{equation}
where, according to the definitions in
\eqref{eq:baseline_feature_estimation}, $J$ is the number of measured runs, $x_{b,k}$ is the $k$th component of baseline feature vector $\mathbf x_{\mathrm b}$, and $\overline x_{j,k}$ is
the $k$th component of mean feature vector $\overline{\mathbf x}_j$ in run $J$.
Thus, the vector $\mathbf b$ introduces random differences between generated runs according to \eqref{eq:run_offset_components}, where the offset amplitude is calculated from raw measurements according to \eqref{eq:between_run_feature_variance}.

Another vector $\mathbf v_m=(v_{1,m},v_{2,m},v_{3,m},v_{4,m},v_{5,m},v_{6,m})^\top$ in \eqref{eq:feature vector} describes cycle-to-cycle deviations of six features within one run. For $k$th feature in generated cycle $m$, its deviation is generated as:
\begin{equation}
v_{k,m}=\sigma_{V,k}\epsilon_{V,k,m},
\quad
\epsilon_{V,k,m}{\sim}\mathcal N(0,1),
\quad k=1,\ldots,6
\label{eq:independent_cycle_deviations}
\end{equation}
where, $\epsilon_{V,k,m}$ is the independent standard normal
random variable, which is drawn once for each feature per generated cycle. 
$\sigma_{V,k}$ is the feature standard deviation calculated from raw measurements, where the feature mean of each measured run is removed to separate cycle variability from differences between runs. Thus, $\sigma_{V,k}$ is calculated as:
\begin{equation}
\sigma_{V,k}
=
\sqrt{
\frac{1}{N-J}{
\displaystyle\sum_{j=1}^{J}\sum_{n=1}^{N_j}
\left(x_{j,n,k}-\overline x_{j,k}\right)^2
}
},
\label{eq:pooled_cycle_feature_sd}
\end{equation}
where, according to the definitions in
\eqref{eq:baseline_feature_estimation}, $x_{j,n,k}$ is feature $k$ of measured
cycle $n$ in run $j$, $\overline x_{j,k}$ is
its run mean, $J$ is the number of measured runs, $N_j$ is the number of valid cycles in that run, and $N=\sum_jN_j$. Thus, the vector $\mathbf v_m$ introduces random differences between generated cycles according to \eqref{eq:independent_cycle_deviations}, where the offset amplitude is calculated from raw measurements according to \eqref{eq:pooled_cycle_feature_sd}.

Similar to $\lambda_R$, the nonnegative gain factors $\lambda_B$ and $\lambda_V$ in \eqref{eq:feature vector} independently control the contribution of run-level and cycle-level variability. Thus, setting all three gain factors to zero generates repeated nominal cycles without variability, while assigning values to the corresponding gain factors introduces random variability across runs, cycles, and states. By using the same random seed, these three variability mechanisms can be reproduced.

In summary, the resulting power profile $P_{\mathrm{GPU}}(t)$ combines measurement-driven GPU power characteristics with independently adjustable cycle duration, power levels, and variability.

\vspace{-5pt}
\subsection{Facility-Level Power Aggregation}
\begin{figure}[t]
\centering
\includegraphics[width=1\columnwidth]{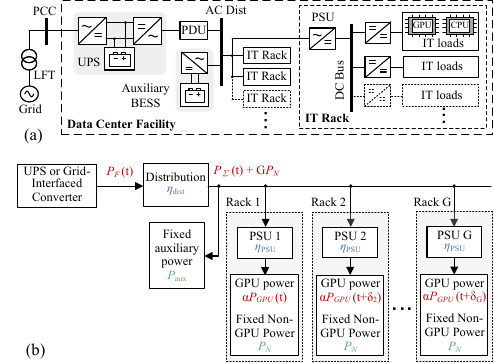}
\vspace{-15pt}
\caption{ Power supply architecture and facility-level power aggregation of data centers — (a) Power supply architecture schematic of a data center, (b) Equivalent power aggregation accounting for GPU power scaling, inter-rack phase offsets, fixed non-GPU/auxiliary loads, and PSU/distribution losses.}
\label{Facility_power}
\vspace{-10pt}
\end{figure}

Fig.~\ref{Facility_power}(a) illustrates a representative data center power supply architecture, where multiple IT racks are supplied from the grid via UPS (or grid-interfaced converters) and distribution network. Within each rack, PSUs convert power for GPUs, CPUs, and other IT equipment. The racks are connected in parallel, while fixed AC auxiliary loads are supplied separately. Fig.~\ref{Facility_power}(b) retains this supply hierarchy as an equivalent power aggregation model.

The generated $P_{\mathrm{GPU}}(t)$ just represents the power demand of a single GPU group at the IT load side. To map it to the rack level in Fig.~\ref{Facility_power}(b), each rack is represented by one scaled copy of $P_{\mathrm{GPU}}(t)$. Then, all racks are aggregated to obtain a larger power demand at facility level, where the relative timing of each rack load should be explicitly controlled because aggregate fluctuations depend on both the deployment scale and the alignment of rack power states. Thus, for multiple equivalent racks (total number is denoted as $G$), the aggregate GPU power is calculated as:
\begin{equation}
P_\Sigma(t)
=
\alpha\sum_{g=1}^{G}P_{\mathrm{GPU}}(t+\delta_g),
\label{eq:aggregation}
\end{equation}
where, $\alpha$ is the common GPU power scaling factor that maps the reference GPU power to the intended per-rack power level. The phase offset $\delta_g$ of rack $g$ is defined as:
\begin{equation}
\delta_g =
\begin{cases}
0, & g=1\\
(1-\kappa)T_0U_g, & g=2,\ldots,G
\end{cases}
\label{eq:synchronous factor}
\end{equation}
where, $G$ is the number of racks, $T_{\mathrm{0}}$ is the nominal cycle duration representing the offset's basic reference scale. The factor $\kappa\in[0,1]$ controls the offset range. When $\kappa=1$, there is $\delta_g$ = 0, so all racks are synchronized without offsets, i.e., $ P_\Sigma(t)=\alpha G P_{\mathrm{GPU}}(t)$. However, when $\kappa=0$, the offset $\delta_g$ can span one nominal cycle, and the resulting phase differences might cause fluctuations across different racks to counteract each other, thereby reducing the fluctuation amplitudes relative to the fully aligned case. In addition, $U_g$ is a uniformly distributed random number, denoted as $U_g \sim \mathcal{U}(0,1)$. It assigns each rack a distinct random time offset within $[0,(1-\kappa)T_0]$ to achieve desynchronization across racks. The same random seed will yield the same $U_g$, ensuring reproducible results.

Following the supply paths in Fig.~\ref{Facility_power}(b), the facility-level power demand at the output of the UPS or grid-interfaced converter is eventually calculated as:
\begin{equation}
\begin{aligned}
P_{\mathrm{F}}(t)
=
\frac{1}{\eta_{\mathrm{dist}}}
\left[
\frac{P_\Sigma(t)+GP_{\mathrm{N}}}
{\eta_{\mathrm{PSU}}}
+
P_{\mathrm{aux}}
\right]
\end{aligned}
\label{eq:facility aggregation}
\end{equation}
where, $P_{\mathrm{N}}$ represents CPU and other non-GPU consumption of each IT rack, and $P_{\mathrm{aux}}$ is fixed auxiliary power. $\eta_{\mathrm{PSU}}\in(0,1]$ is the common PSU efficiency, and $\eta_{dist}\in(0,1]$ is the distribution efficiency, used for characterizing the corresponding power losses. For conversion efficiencies and fixed non-GPU and auxiliary power
demands, the mapping in \eqref{eq:facility aggregation} introduces a linear relationship with a fixed offset between the aggregated GPU power and the facility-level demand.

The resulting $P_{\mathrm{F}}(t)$ allows the electrical responses of the power grid and UPS/grid-interfaced converter to workload power variations to be examined, while retaining the impacts of deployment scale and rack synchronization. Note that if the distribution network and IT racks are also detailed in the electrical model, the generated GPU power profiles $P_{\mathrm{GPU}}(t)$ can be directly applied at the corresponding load interfaces without the need for facility-level power aggregation.

\begin{figure*}[t]
\centering
\includegraphics[width=2\columnwidth]{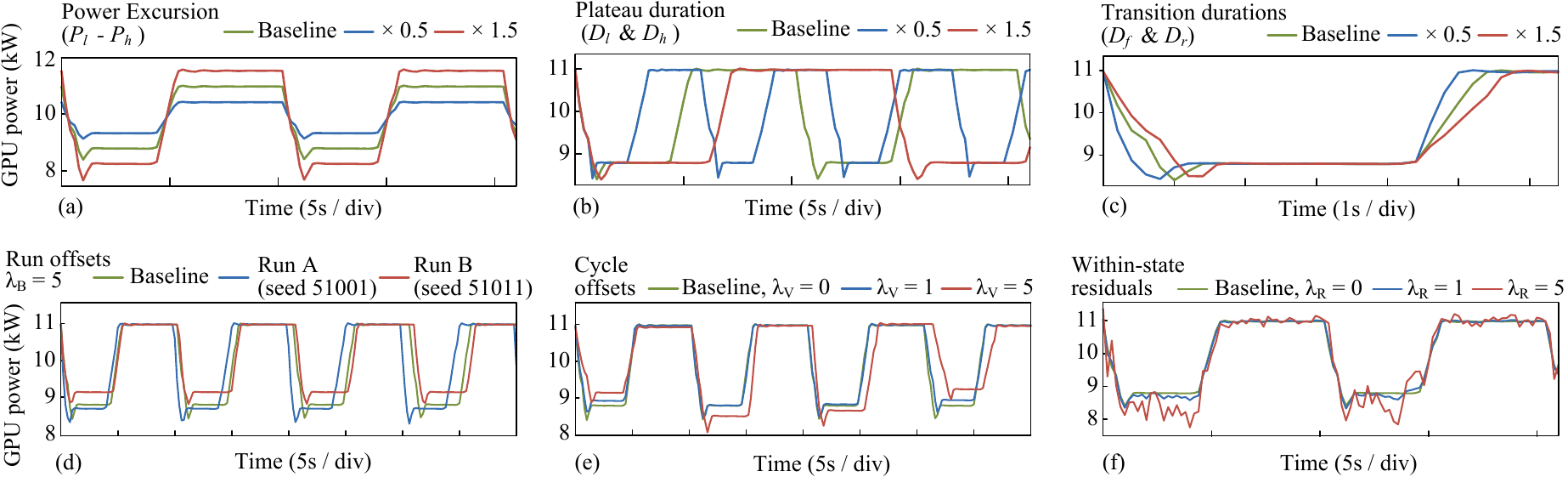}
\vspace{-5pt}
\caption{Impacts of configurable cycle features and variability on generated GPU power profiles — (a) power plateaus $P_{h}$ and $P_{l}$, (b) plateau duration $D_{h}$ and $D_{l}$, (c) Transition duration $D_{r}$ and $D_{f}$, (d) Run-to-run feature offsets, (e) Cycle-to-cycle feature deviations, (f) Within-state residuals.}
\label{Test_configurable_cycle}
\vspace{-5pt}
\end{figure*}

\begin{figure*}[t]
\centering
\includegraphics[width=2\columnwidth]{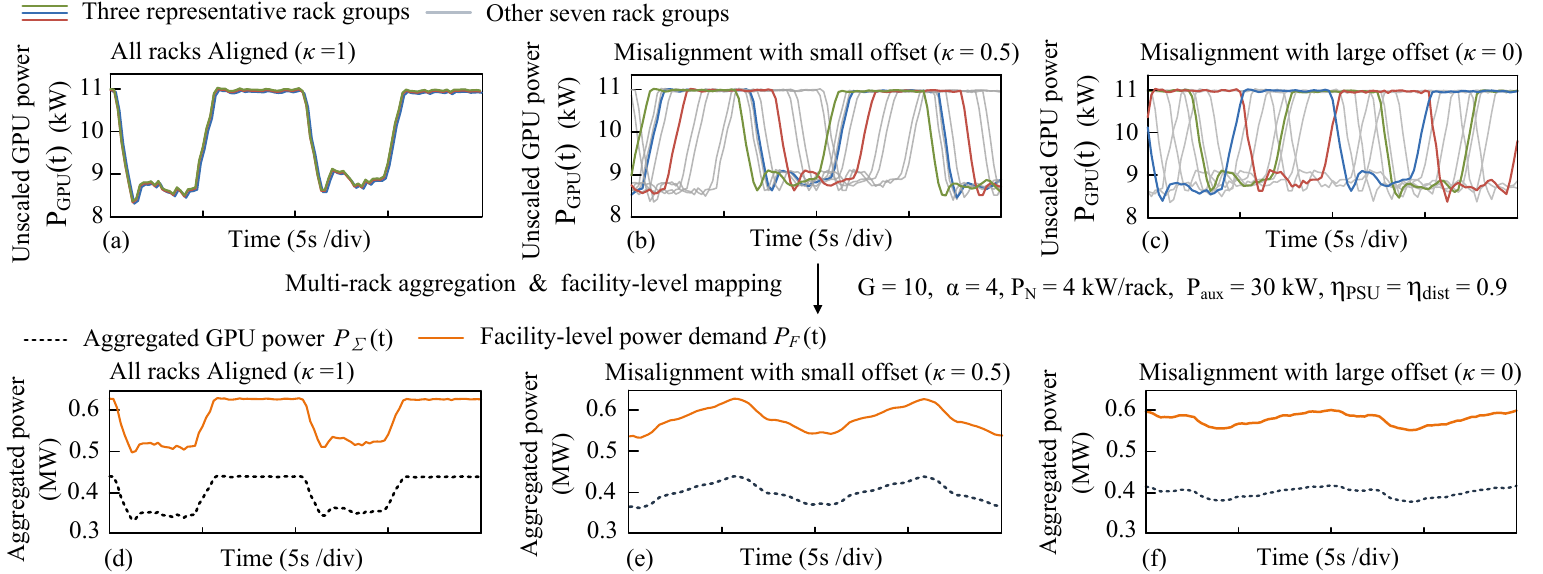}
\vspace{-5pt}
\caption{Impacts of inter-rack synchronization on GPU power aggregation and facility-level power demand — (a), (b), and (c): Individual GPU power profiles with different synchronization factors $\kappa=1$, $0.5$, and $0$;
(d), (e), and (f): Corresponding aggregated power of multiple racks and facility-level power demand.}
\label{Test_facility_power}
\vspace{-10pt}
\end{figure*}

\section{Demonstration of AI Load Power Profile Configuration}
This section demonstrates the configuration flexibility of power profiles generated by the proposed framework, where the same measurement-driven state templates are extracted and applied according to the procedure in Section \ref{CPPG}.

\vspace{-10pt}
\subsection{Configurable Features} \label{Configurable_Features}
The baseline cycle features can provide a power profile reference from original measurements for subsequent comparison. Based on the 661 valid measured cycles in three measured runs of the selected NLR Llama-2 70B LoRA dataset \cite{Vercellino2026Profiles}, the baseline cycle feature parameters are calculated according to \eqref{eq:baseline_feature_estimation} and listed in Table~\ref{tab:system_parameters}. Using them as desired features can generate a baseline power profile according to \eqref{eq:waveform}. On this basis, Fig. \ref{Test_configurable_cycle}(a)--(c) demonstrates the configurability of 0.5- and 1.5-fold changes in power excursion, workload timing, and transition speed, where all variability gains are set to zero.

In Fig. \ref{Test_configurable_cycle}(a), the power plateaus are scaled to represent different excursion magnitudes. Although cycle timing remains unchanged, the variations in power excursion magnitude will correspondingly change the falling and rising rates, enabling the examination of their combined effects. As shown in Fig. \ref{Test_configurable_cycle}(b), although transition durations and power plateaus remain fixed, both plateau durations $D_l$ and $D_h$ are scaled to generate more frequent or more widely spaced power cycles, and also change the relative time occupied by the plateau and transition states. Thus, the average power in one cycle also varies despite unchanged plateau power levels. Moreover, adjusting transition durations $D_f$ and $D_r$ allows different transition speeds to be compared at a common cycle period and power level, as illustrated in Fig. \ref{Test_configurable_cycle}(c).

\vspace{-8pt}
\subsection{Configurable Variability}
Three variability mechanisms are examined separately in Fig. \ref{Test_configurable_cycle}. Their disturbance magnitudes are estimated from the measurements, but the quantities themselves are stochastic realizations, depending on the random seeds. A gain factor of 0 disables the corresponding variability, a gain factor of 1 uses the fitted baseline variability scale, whereas a gain factor of 5 provides a scenario of amplified variability. The original random seeds are retained in each comparison. 

Fig. \ref{Test_configurable_cycle}(d) shows run-level offsets using $\lambda_B=5$ but with different random seeds. Across all cycles in each run, power levels and state durations remain the same, but these features differ from other runs. The differences will accumulate as relative timing shifts over successive cycles. As shown in Fig. \ref{Test_configurable_cycle}(e), cycle-to-cycle deviations in power levels and state durations are enlarged as the gain factor $\lambda_V$ increases from 1 to 5. In Fig. \ref{Test_configurable_cycle}(f), when the within-state residual gain $\lambda_R$ increases from 1 to 5, the local power deviations become more pronounced with unchanged cycle features. Thus, the separate gains allow these sources of variability to be examined independently.

\vspace{-5pt}
\subsection{Configurable Rack Synchronization and Power Aggregation}
In the demonstration cases of facility-level power aggregation, ten equivalent rack groups are involved ($G$ = 10), using the same GPU power profile $P_{\mathrm{GPU}}(t)$ and scaling factor $\alpha$, but different synchronization factors $\kappa$ from 1 to 0. As shown in Figs. \ref{Test_facility_power}(a)--(c), the power of each rack changes simultaneously when $\kappa=1$, but reducing $\kappa$ can increase the temporal differences among the groups, where three representative groups are highlighted and the remaining seven are shown in gray to prevent overlapping waveforms from affecting the visualization. Correspondingly, as shown in Figs. \ref{Test_facility_power}(d)--(f), aligned power changes reinforce the excursions of aggregated power $P_\Sigma(t)$. In contrast, the temporal distribution of power across different racks can reduce power excursions, and this smoothing effect is enhanced as $\kappa$ decreases. 

Moreover, the fixed non-GPU loads ($P_N=4$ kW per equivalent rack group) and auxiliary power ($P_{\mathrm{aux}}=30$ kW) raise the overall power demand, and the conversion efficiencies ($\eta_{\mathrm{PSU}}=\eta_{\mathrm{dist}}=0.9$) scale the power linearly to obtain the facility-level power demand $P_{\mathrm{F}}(t)$. Note that these parameters can be adjusted according to operating conditions.  In summary, the scaling, alignment, and mapping settings allow different facility-level deployment scenarios to be examined using a common GPU workload representation. 

\vspace{-5pt}
\section{Application Cases}
\subsection{Benchmark System}
\begin{figure}[t]
\centering
\includegraphics[width=0.96\columnwidth]{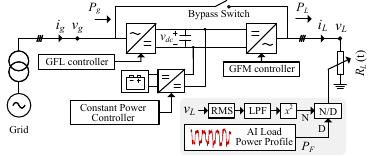}
\vspace{-5pt}
\caption{Benchmark system of a UPS-applied AI data center for testing generated power profiles.}
\label{System Structure}
\vspace{-10pt}
\end{figure}

To showcase the effectiveness and advantages of the proposed AI load power profile generation method, typical application cases are given in this section based on the electromagnetic transient (EMT) simulation of a UPS-based data center benchmark system, as shown in Fig. \ref{System Structure}. Specifically, the UPS consists of a grid-following (GFL) rectifier for DC-link voltage regulation, a grid-forming (GFM) inverter to establish the load-side AC voltage and supply power to the load (with a switch-level current limiter \cite{CurLim_review}), and a battery storage system interfaced via a bidirectional DC/DC converter that operates under constant charging-power control. The UPS's downstream power delivery chain is equivalent to a balanced three-phase load at the inverter output implemented as variable resistors \cite{VasquezPlaza2026UPS}. During normal operation, the per-phase resistance is updated as
$R_{L}(t)=V_{\mathrm{L,rms}}^{2}(t)/P_{\mathrm{F}}(t)$, where $V_{\mathrm{LL,rms}}(t)$ is the filtered line-to-line RMS voltage at the load terminals, and $P_{\mathrm{F}}(t)$ is the facility-level power profiles generated from \eqref{eq:facility aggregation}. Therefore, the active power drawn at the inverter AC output can track the given power profile. The main system parameters and the adopted baseline parameters for power profile generation are given in Table \ref{tab:system_parameters}.

\vspace{-5pt}
\subsection{Electrical Response Tests of Load Power Features}
\begin{figure*}[t]
\vspace{-10pt}
\centering
\includegraphics[width=1.96\columnwidth]{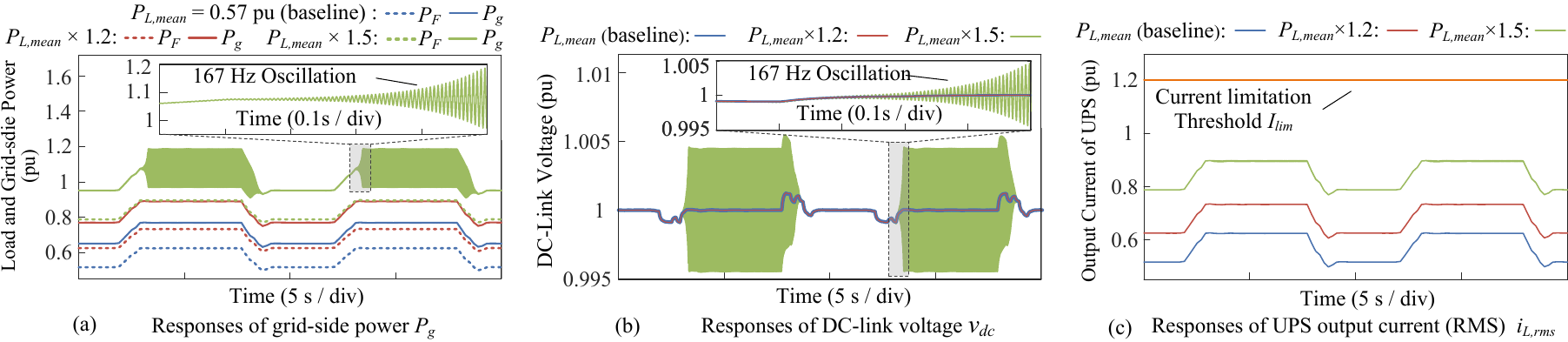}
\vspace{-5pt}
\caption{Dynamic responses of UPS-based data center systems using generated power profiles with different load power means $P_{L, mean}$ — (a) Generated load power and corresponding grid-side power responses, (b) DC-link voltage responses; (c) UPS output RMS current responses.}
\label{Case_base}
\end{figure*}

The electrical responses of the UPS-based data center system at different levels of mean load power are compared in Fig.~\ref{Case_base}. Based on the baseline parameters in Table \ref{tab:system_parameters}, the corresponding mean load power is calculated as $P_{\mathrm{L, mean}}=0.57~\mathrm{pu}$ on the power base of 1 MVA. Two comparative cases increase the mean load power to $1.2P_{\mathrm{L, mean}}$ and $1.5P_{\mathrm{L, mean}}$, where the low- and high-power plateaus are shifted by the same value, keeping the unchanged power excursion and cycle durations. Other parameters rremain at the same baseline values.

For the baseline case and the case of $1.2P_{\mathrm{mean}}$, the grid-side power $P_g$ follows the load power profile $P_F$, as shown in Fig.~\ref{Case_base}(a), where the higher level of $P_g$ relative to $P_F$ accounts for battery charging power and conversion losses.
Fig.~\ref{Case_base}(b) shows that the DC-link voltage $v_{dc}$ exhibits small deviations during the rising and falling transitions, but it can return to its reference rapidly due to the rectifier's DC-link voltage control. In the case of $1.5P_{\mathrm{mean}}$, a 167~Hz oscillation occurs during the high power plateau, and it is mitigated after the load reduces to the low-power plateau. Meanwhile, Fig.~\ref{Case_base}(c) shows that the UPS output current (RMS) $i_{L, rms}$ changes with the load power but remains below the current limitation threshold $I_{lim}$. Thus, such oscillation response is not related to nonlinear current limiting and depends primarily on the steady-state operating point, which is a typical small-signal instability caused by an increase in load \cite{Salem2025GFMReview}. It can be verified by detailed frequency-domain analysis, which is beyond the scope of this paper and will not be discussed here.

\begin{table}[t]
    \centering
    \footnotesize
    \setlength{\tabcolsep}{1.6mm}
    \renewcommand{\arraystretch}{1.1}
    \caption{System Specifications and Baseline Power Profile Parameters}
    \label{tab:system_parameters}

    \begin{tabular}{@{}ccc@{}}
        \hline\hline
        \textbf{Parameter} & \textbf{Description} & \textbf{Value} \\
        \hline

        \multicolumn{3}{c}{\textbf{System Specifications}} \\
        \hline

        $f_g$
        & Grid frequency
        & $50~\mathrm{Hz}$ \\
        \hline

        $V_{\mathrm{g}}$, $V_{\mathrm{L}}$
        & Grid- and load-side voltage (L--L, RMS)
        & $0.48~\mathrm{kV}$ \\
        \hline

        $S_{\mathrm{rec}}$
        & Rated capacity of rectifier
        & $1.5~\mathrm{MVA}$ \\
        \hline

        $S_{\mathrm{inv}}$, $S_{\mathrm{dc}}$
        & Rated capacity of inverter
        & $1~\mathrm{MVA}$ \\
        \hline



        $V_{\mathrm{dc}}^*$
        & DC-link voltage reference
        & $0.9~\mathrm{kV}$ \\
        \hline

        $V_{\mathrm{bat}}$
        & Battery-side voltage
        & $0.6~\mathrm{kV}$ \\
        \hline

        $C_{\mathrm{dc}}$
        & DC-link capacitance
        & $20~\mathrm{mF}$ \\
        \hline

        $P_{\mathrm{bat0}}^*$
        & Battery charging power reference
        & $0.1~\mathrm{MW}$ \\
        \hline

        \multicolumn{3}{c}{
            \textbf{Baseline Parameters for Power Profile Generation}
        } \\
        \hline
        
        $P_l$, $P_h$
        & GPU low- and high-power plateaus
        & $8.77, 10.97~\mathrm{kW}$ \\
        \hline
        
        $D_f$, $D_r$
        & Falling- and rising-transition durations
        & $0.62$, $0.77~\mathrm{s}$ \\
        \hline

        $D_l$, $D_h$
        & Low- and high-power plateau durations
        & $3.81$, $5.01~\mathrm{s}$ \\
        \hline
        

        $\lambda_R$, $\lambda_B$, $\lambda_V$
        & Variability gains
        & $0$ \\
        \hline

        $\kappa$
        & Inter-rack synchronization factor
        & $1$ \\
        \hline

        $G$
        & Number of equivalent racks
        & $10$ \\
        \hline

        $\alpha$
        & GPU power scaling factor
        & $4$ \\
        \hline

        $\eta_{\mathrm{PSU}}$, $\eta_{\mathrm{dist}}$
        & PSU and Distribution efficiency
        & $0.9$ \\
        \hline

        $P_N$
        & Fixed non-GPU power per rack
        & $4~\mathrm{kW}$ \\
        \hline

        $P_{\mathrm{aux}}$
        & Fixed AC auxiliary power
        & $30~\mathrm{kW}$ \\

        \hline\hline
    \end{tabular}
    \vspace{-10pt}
\end{table}

\begin{figure*}[t]
\centering
\includegraphics[width=1.96\columnwidth]{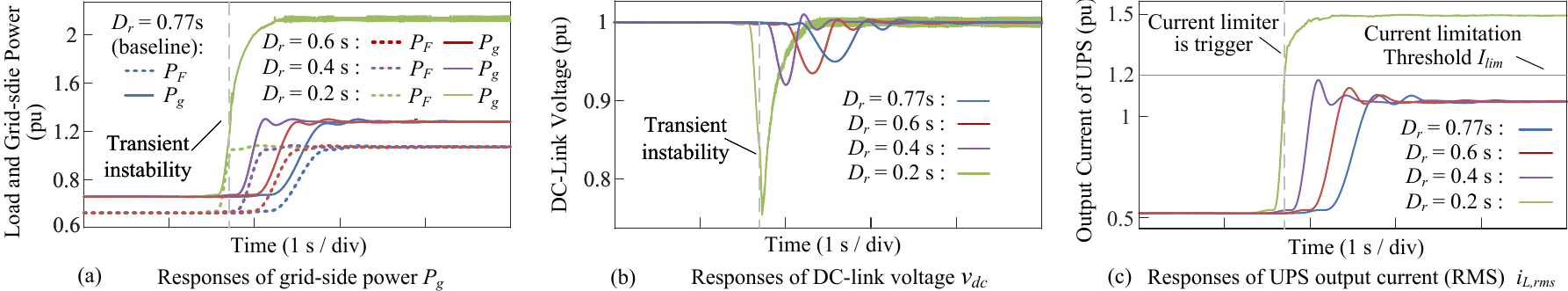}
\vspace{-5pt}
\caption{Dynamic responses of UPS-based data center systems using generated power profiles with different rising transition durations $D_r$ — (a) Generated load power and corresponding grid-side power responses, (b) DC-link voltage responses; (c) UPS output RMS current responses.}
\label{Case_rise_rate}
\vspace{-12pt}
\end{figure*}

The impacts of load power rise rate on system responses are tested in Fig.~\ref{Case_rise_rate} by adjusting the rising-transition duration $D_r$. The baseline $D_r=0.77~\mathrm{s}$, and the comparison cases are $D_r=0.6$, $0.4$, and $0.2~\mathrm{s}$. The low- and high-power plateau levels and the other profile settings remain unchanged, so all cases have the same steady-state operating point, while a shorter $D_r$ produces a larger load power rise rate. Note that, to make the impacts of rapid load changes more significant, the high-power plateau level is increased to 20 kW, and the bandwidth of the rectifier DC-link voltage-control loop is reduced relative to the test cases of mean power in Fig.~\ref{Case_base}.

As shown in Fig.~\ref{Case_rise_rate}(a) and (c), for $D_r=0.77$, $0.6$, and $0.4~\mathrm{s}$, all grid-side powers settle at the same high-power plateau, while all UPS output RMS currents also settle to the same high-current plateau below the current limitation threshold. However, the current overshoot response during the rising transition becomes gradually larger as $D_r$ decreases. The DC-link voltage also exhibits a deeper sag as the transition becomes faster, as shown in Fig.~\ref{Case_rise_rate}(b). When $D_r=0.2~\mathrm{s}$, the current overshoot exceeds the threshold and triggers the switch-level current limiter in the inverter, introducing additional nonlinear dynamics \cite{Mohiuddin2025TwoStage}. The resulting deep and rapid DC-link voltage sag to approximately 0.75~pu may lead to transient instability and inverter control failure. Thus, transient overcurrent risks may change the subsequent system response, especially when the power transition is rather fast.

These application cases demonstrate the flexibility advantages of the proposed configurable power profiles, which can extend the comparison to wider ranges of power magnitude and transition rate, thereby revealing the small-signal oscillation risk and the nonlinear transient response that is absent from the baseline condition.

\vspace{-8pt}
\subsection{Electrical Response Tests of Load Power Variability and Synchronization}

\begin{figure*}[t]
\centering
\includegraphics[width=1.96\columnwidth]{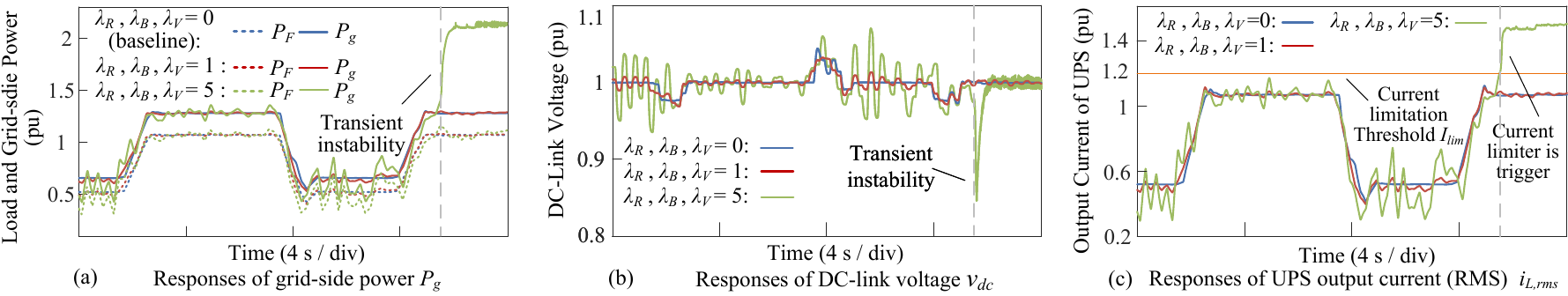}
\vspace{-5pt}
\caption{Dynamic responses of UPS-based data center systems using generated power profiles with different variability gains $\lambda_R$, $\lambda_B$, and $\lambda_V$ — (a) Generated load power and corresponding grid-side power responses, (b) DC-link voltage responses; (c) UPS output RMS current responses.}
\label{Case_rise_variability}
\end{figure*}

\begin{figure*}[t]
\centering
\includegraphics[width=1.96\columnwidth]{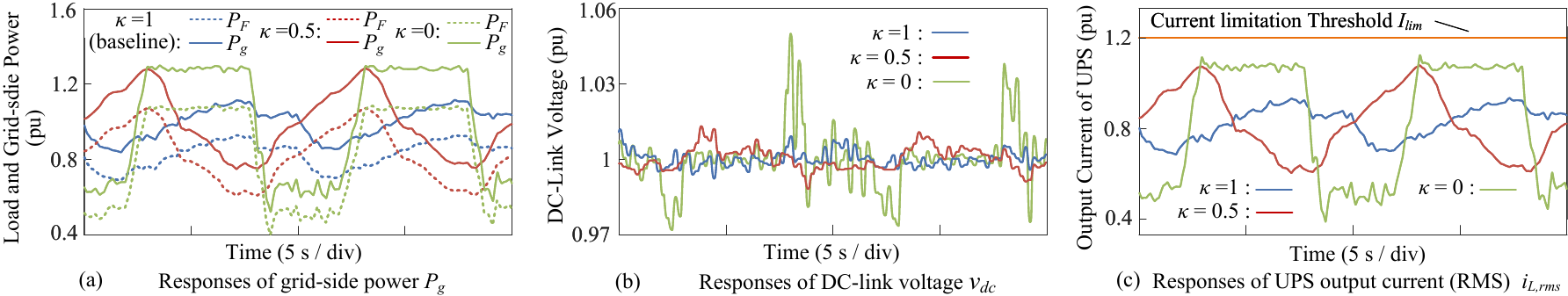}
\vspace{-5pt}
\caption{Dynamic responses of UPS-based data center systems using generated power profile with different synchronization factors $\kappa$ — (a) Generated load power and corresponding grid-side power responses, (b) DC-link voltage responses; (c) UPS output RMS current responses.}
\label{Case_sychronization}
\vspace{-10pt}
\end{figure*}

The impacts of random variability in load power on system responses are examined in Fig.~\ref{Case_rise_variability}, where the baseline variability gains are $\lambda_R=\lambda_B=\lambda_V=0$, while the comparison cases set them to 1 and 5 to scale the variability magnitude. With all gains set to zero, the successive load power cycles are identical, giving similar electrical responses across cycles. Setting these gains to 1 introduces variations in the generated load power profile $P_F$, leading to fluctuation responses in $P_g$, $v_{dc}$, and $i_{L, rms}$. With gains set to 5, the within-state fluctuations and the differences between cycles become more significant, resulting in different responses of the two successive power cycles. Specifically, as shown in Fig.~\ref{Case_rise_variability}, $i_{L, rms}$ is always below the limitation threshold $I_{lim}$ during the first cycle. However, in the next cycle, a random power excursion after the rising transition drives $i_{L, rms}$ beyond $I_{lim}$ and activates the limiter, leading to a sharp DC-link voltage drop and transient instability. Thus, compared to the prescribed ideal periodic power profile, the proposed configurable power profiles can provide more test conditions considering random variations in loads and reveal potential transient issues.

By comparing synchronization factors $\kappa=1$, $0.5$, and $0$, the effects of inter-rack alignment on UPS responses are shown in Fig.~\ref{Case_sychronization}, where the same power profiles and other parameters are used in each rack. When $\kappa=1$, the load power of all racks are aligned, producing a large aggregate power excursion and sharp power transitions, as shown in Fig.~\ref{Case_sychronization}(a). 
Reducing $\kappa$ introduces larger relative time offsets to spread the power transitions of different racks over time, and the aggregate load power becomes smoother. The corresponding grid-side power follows a similar trend, with its peak decreasing from approximately 1.3~pu ($\kappa=1$) to 1.1~pu ($\kappa=0$). Fig.~\ref{Case_sychronization}(b) shows that the DC-link voltage deviations also become smaller as $\kappa$ decreases. The output RMS current follows the change trend of the load power profile, which exhibits lower peaks, narrower fluctuation ranges, and less abrupt changes when using a smaller $\kappa$. Thus, the smoother aggregate power demand reduces the power imbalance that the DC link has to absorb during workload transitions and eases the current response required from the UPS. These reductions in voltage excursions and current peaks can help alleviate the conditions that lead to oscillations and transient instability, as observed in the aforementioned cases. 

In summary, these application cases show that multiple factors, including power magnitude, transition speed, variability, and inter-rack synchronization, affect the dynamic response of the UPS-based data center systems. By configuring these factors within a common measurement-driven cycle structure, the proposed method enables controlled comparisons beyond the conditions contained in a fixed measured power trace. As a result, it can facilitate the identification of workload scenario boundaries that challenge the data center power supply system.

\section{Conclusion}
This paper develops a configurable workload power profile generation method for AI data centers. Based on the extracted state templates from GPU power measurements, key properties of power profiles, including power levels, state durations, variability, rack synchronization, additional loads, and conversion efficiency, can be flexibly adjusted to provide various load excitations. The application cases in a UPS-based data center system show that configurable power profiles can cover various load operating conditions to evaluate the dynamic responses, stability states, and operational limits of data center systems. Future work will focus on linking specific training settings to power profiles for more practical load excitation configuration.

\bibliographystyle{IEEEtran}
\vspace{-14pt}
\bibliography{Mybib}

\end{document}